\ifdefined\XeTeXversion
  \documentclass[journal]{IEEEtran}
  \usepackage[no-math]{fontspec}
  \usepackage{xeCJK}
\else
  \documentclass[journal, dvipdfmx]{IEEEtran}
\fi
\usepackage{graphicx}
\usepackage{threeparttable}

\ifCLASSOPTIONcompsoc
\usepackage[caption=false,font=normalsize,labelfont=sf,textfont=sf]{subfig}
\else
\usepackage[caption=false,font=footnotesize]{subfig}
\fi

\usepackage{color}
\usepackage{footnote}
\usepackage{booktabs,array}
\usepackage{amsmath}
\usepackage{amsfonts}
\usepackage{bm}
\usepackage{cite}
\usepackage{empheq}

\usepackage{url}
\newenvironment{experimentoutput}
  {\par\smallskip\begingroup\small\interlinepenalty=10000\relax\setlength{\parindent}{0pt}\raggedright}
  {\par\endgroup\smallskip}

\begin{document}

\title{Mechanism Operations in Learned Representation Space Using Structured Natural Language \\ {\Large ---Preliminary Study on Context-Guided Operations and Design-Intent Injection---}}

\author{Kazuki~Abe and Kenjiro~Tadakuma%
\thanks{Kazuki Abe and Kenjiro Tadakuma are with Osaka University, Toyonaka, Japan. Corresponding Author: Kazuki Abe, E-mail: kazuki.abe.org@gmail.com.}}

\markboth{}%
{Abe and Tadakuma: Mechanism Operations Using Structured Natural Language}

\maketitle

\begin{abstract}
The initial stage of mechanical mechanism synthesis is difficult to formalize; traditionally, it has relied solely on the creative insights of experienced designers. This paper introduces a methodology for mechanism synthesis that leverages the characteristics of the representation space within AI models. Focusing on the fact that conceptual relationships within the representation space shift dynamically depending on the context, the study attempts to extract and utilize both conceptual knowledge and operational methods from the learned model (Representation Space Operation, Design in Learned Representation Space). We structure the otherwise unformalized process of mechanism synthesis as a design problem represented by a matrix of ``abstract axes'' and ``phase axes.'' By formulating this structure using "structured natural language, we conduct an exploratory investigation into how conceptual-level operations---such as abstraction, concretization, analogy, and synthesis, at which the representation space excels---contribute to mechanism synthesis.
\end{abstract}

\IEEEpeerreviewmaketitle

\section{Introduction}
\label{sec_label_04011003}

\IEEEPARstart{M}{ECHANISM} synthesis has long relied heavily on designers' experience and intuition. Component design and optimization often have well-defined design spaces. In the early stages of mechanism synthesis, however, designers face multiple interacting sources of uncertainty before they can even formulate the problem. With little guidance, they move between concrete structures and abstract concepts, draw a succession of analogies, and sometimes experiment with ideas in ways reminiscent of the four basic arithmetic operations.

Advances in artificial intelligence (AI) have prompted growing interest in applying AI to design problems~\cite{ab1,ab2,ab3,ab4}. Although researchers have extensively studied well-defined design problems, comparatively little work appears to address the early stages of mechanism synthesis, when the problem has yet to be formalized.

Modern deep learning models, including large language models (LLMs), encode the features and meaning of their inputs in a representation space. They can perform inference and generate outputs by transforming and analyzing the geometric structure of this space. They can also process context, that is, the connections among pieces of information. The ability to selectively emphasize the information that appears most plausible in context may be useful even before a synthesis problem has been formally defined.

We therefore propose using structured natural language to guide operations on mechanisms in a learned representation space. We combine context frames organized along two axes, abstraction and phase, with a computational paradigm in which context governs operations in the learned representation space. We call this paradigm Learned Representation Space Computation (LRSC). It may allow designers to manipulate concepts interactively and check whether semantic constraints are satisfied as they explore designs, even when the model's internal workings are opaque. We investigate the extent to which operations such as abstraction, concretization, analogy, and synthesis are feasible in mechanism synthesis.

\section{Mechanism Operations in a Learned Representation Space}
\label{sec_label_04010950}

\begin{figure}[!t]
    \leavevmode
    \centering
    \includegraphics[width=0.8\linewidth]{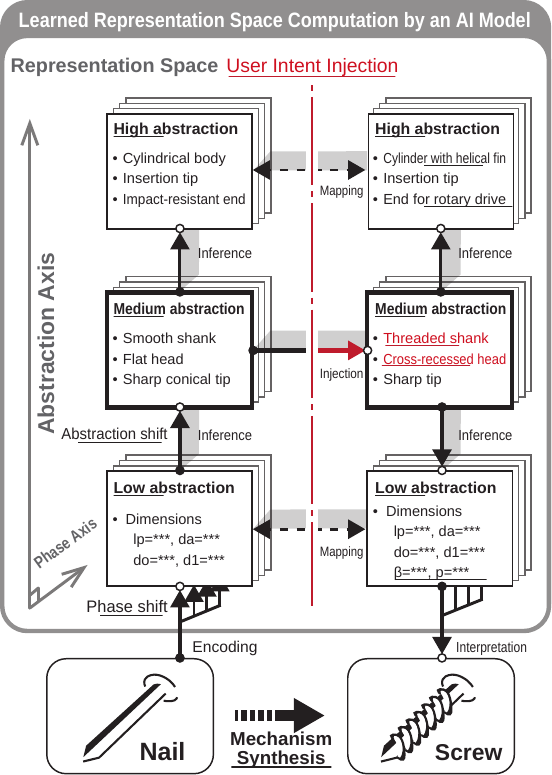}
    \caption{Framework for mechanism synthesis in a learned representation space, illustrated by the transition from a nail to a screw.}
    \label{fig_label_07023612}
\end{figure}

AI models include LLMs, large multimodal models (LMMs), and foundation models. We focus on models that encode learned concepts as distributed representations in a multidimensional vector space. Unless otherwise specified, the term \emph{AI model} refers hereafter to a model with such a representation space.\footnote{Genetic algorithms, expert systems, and simple neural networks fall outside the scope of this study.}

For the models considered here, training on large datasets jointly optimizes three broad stages:
\begin{enumerate}
    \item Embedding:\\Each input concept is mapped to a multidimensional vector in the representation space.
    \item Transformer:\\Each representation is transformed into the next according to context.
    \item Unembedding:\\Concepts or information are reconstructed from the representation space and returned as output.
\end{enumerate}
During training, backpropagation provides the gradients used to optimize the parameters of each network. The model learns to interpret the input context and assign high probabilities to appropriate outputs.

\subsection{Learned Representation Space}
\label{sec_label_04010934}

The embedding stage maps each input token to a multidimensional vector that represents the corresponding concept in distributed form. The following familiar example illustrates a property of this space:
\begin{equation}
    \vec{\text{(King)}} - \vec{\text{(Man)}} + \vec{\text{(Woman)}} \approx \vec{\text{(Queen)}}
\end{equation}
This example illustrates how vector arithmetic can capture relationships between concepts. It is only a schematic illustration. The actual vector representations and transformations involved in embedding, Transformer processing, and unembedding are considerably more complex.

We treat the manipulation of concepts in this learned representation space as a form of computation. This view underlies our approach to mechanism operations.

\subsection{Context Frames and Representation Space Operations}
\label{sec_label_04010915}

\begin{table}[!t]
    \caption{Examples of representation space operations that context frames may elicit.}
    \label{tab_label_04010017}
    \centering
    \footnotesize
    \begin{tabular}{@{}>{\raggedright\arraybackslash}p{0.32\linewidth}|>{\raggedright\arraybackslash}p{\dimexpr0.68\linewidth-2\tabcolsep-\arrayrulewidth\relax}@{}}
        \toprule
        Operation & Description \\
        \midrule
        Analogy & Extract a relation and apply it to another object. \\
        Interpolation & Fill gaps between elements. \\
        Logical operations & Apply the four basic arithmetic operations to concepts. \\
        \midrule
        Abstraction & Identify a shared abstract concept from a given perspective. \\
        Concretization & Derive details or structure from a given perspective. \\
        Assembly & Combine concepts or features from a given perspective. \\
        Decomposition & Identify constituent elements from a given perspective. \\
        Inconsistency detection & Identify elements that violate constraints. \\
        \bottomrule
    \end{tabular}
\end{table}

The Transformer adjusts representations of input concepts according to context. It dynamically changes relationships among concepts in the representation space, enabling context-sensitive inference and generation~\cite{tr1}.

We use this probabilistic adaptation to context to elicit rules for manipulating concepts. Specifically, we frame the input text in a way that cues the desired operation. This context frame guides how the Transformer manipulates concepts in the representation space, and the model returns tokens expressing the result of abstraction, concretization, analogy, synthesis, or another intended operation.

We call these operations \emph{representation space operations}. A context frame prompts the model to manipulate concepts according to rules it has internalized during training, without requiring the user to specify a step-by-step procedure. We anticipate that context frames can elicit operations such as those listed in Table~\ref{tab_label_04010017}.

\subsection{Computation and Design in a Learned Representation Space}
\label{sec_label_04012435}

A model's learned representation space and the processes it uses to draw analogies and generate outputs may support complex conceptual operations guided by context frames. We define \emph{Learned Representation Space Computation} (LRSC) as a paradigm in which context guides the use of a model's extensive knowledge and implicitly learned operations to perform conceptual computations that have yet to be formalized.

We call the application of LRSC to mechanism design \emph{Learned Representation Space Design} (LRSD). In this framework, a \emph{mechanism operation} corresponds to a procedure for carrying out operations in the representation space.

\subsection{Structured Natural Language}
\label{sec_label_04010909}

\begin{figure}[!t]
    \leavevmode
    \centering
    \includegraphics[width=0.8\linewidth]{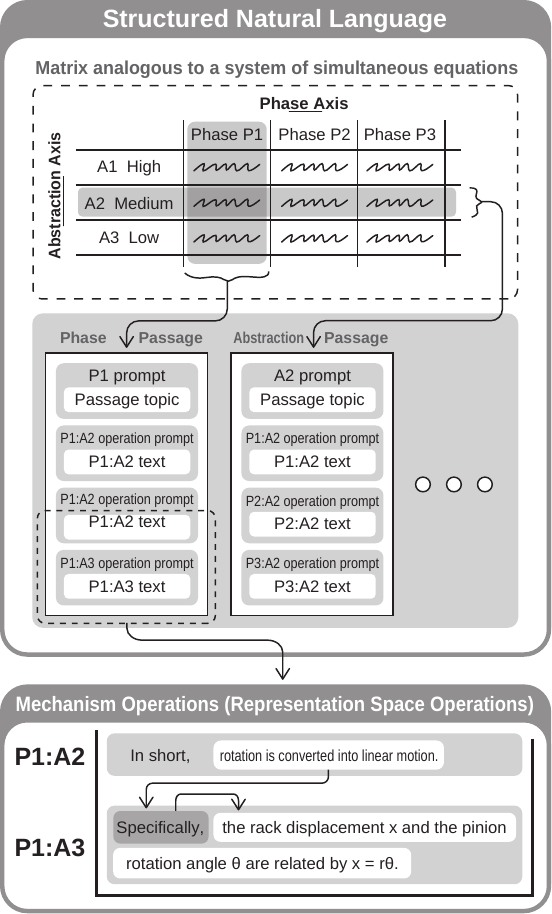}
    \caption{Relationship between context and concepts in mechanism operations guided by structured natural language.}
    \label{fig_label_07024036}
\end{figure}

Natural language is a primary means of conveying concepts and context. It can serve as a context frame that guides the manipulation of concepts in a learned representation space. Compared with images or 3D data, natural language offers considerable flexibility in expressing abstractions. This flexibility currently makes it particularly useful for guiding complex conceptual operations.

We investigate how to implement LRSC in natural language. We insert the concepts to be manipulated into a context frame that specifies the operation. The resulting text guides an AI agent's operations in the representation space. Prior work suggests that natural prose resembling the model's training data can be more effective than structured prompts that require users to explicitly decompose the input in advance~\cite{ta1}. Accordingly, we design our context frames to read as natural prose.

\subsection{Mechanism Operations and Propagation by Analogy with Simultaneous Equations}
\label{sec_label_05131113}

Structure and function are closely intertwined in mechanism synthesis. Designers must explicitly address the relationships between abstract concepts and concrete structures while accounting for dependencies among design elements and the constraints on them.

We represent a mechanism as a two-dimensional matrix with an abstraction axis and a phase axis. This matrix forms the basis of our structured natural language. Expressing its contents in natural language allows users to interpret the matrix intuitively and inject design intent. We call a passage that spans levels of abstraction an \emph{abstraction passage} and one that spans phases a \emph{phase passage}.

Maintaining consistency within each passage may allow information to propagate through the matrix much as constraints propagate through a system of simultaneous equations. When a user injects new design intent into the text of a cell shared by an abstraction passage and a phase passage, the change would propagate through successive passages to preserve consistency. Users could thus see where they are introducing intent in terms of both abstraction level and phase, and interactively explore mechanisms before formally defining the synthesis problem.

\section{Proof of Concept for Mechanism Operations}
\label{sec_label_04015317}

We investigate whether computation in a learned representation space can support the proposed abstraction and phase passages. We examine two questions. Because we test rows and columns independently, we leave consistency at their intersections and the order of propagation for future work.
\begin{enumerate}
    \item Can context frames elicit the intended mechanism operations?
    \item When a user injects design intent into part of a passage, do changes propagate through the passage to maintain consistency?
\end{enumerate}

\subsection{Experimental Setup}
\label{sec_label_05150828}

\begin{figure}[!t]
    \leavevmode
    \centering
    \includegraphics[width=1\linewidth]{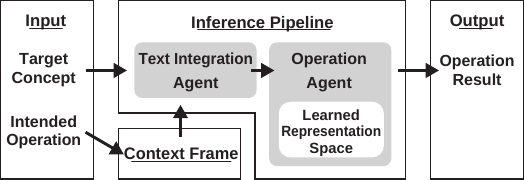}
    \caption{Overview of the inference pipeline used in the proof-of-concept experiments.}
    \label{fig_label_07183734}
\end{figure}

We ran the inference server, model, and inference pipeline locally on a PC running Windows~11 with an Intel Core i9-14900KF processor and 64~GB of RAM. We used Qwen3.6 27B Q6 for inference on an NVIDIA RTX 6000 Ada GPU.

We prepared the following two context frames to test mechanism operations. We reproduce the Japanese prompts and outputs in their original language throughout the experiments. Note: All prompts and model outputs were originally created in Japanese; however, English translations have been provided alongside them for readability.
\begin{itemize}\small
    \item Abstraction Passage: この文章は【Topic】の【Phase Axis】を説明する。要約すると【A1】であり、平たく説明すれば【A2】である。より具体的には【A3】と説明することができる。
    \item Phase Passage: この文章は【Topic】の【Abstraction Axis】を説明する。これは【P1】という物理的原理に基づき、【P2】という機械的機能を実現する。入力と出力の個数はそれぞれ【P3】であり、【P4】という拘束関係を満たす。
\end{itemize}
(in English)
\begin{itemize}\small
    \item Abstraction Passage: This passage describes the 【Phase Axis】 of 【Topic】. In summary, it is 【A1】. In simple terms, it is 【A2】. More specifically, it can be described as 【A3】.
    \item Phase Passage: This passage describes the 【Abstraction Axis】 of 【Topic】. It is based on the physical principle of 【P1】 and performs the mechanical function of 【P2】. The numbers of inputs and outputs are 【P3】, respectively, and the mechanism satisfies the constraint relation 【P4】.
\end{itemize}

We encoded the context frames and passages in JSON. For each axis, an AI agent integrates the text into a coherent passage. These agents work with several other AI agents that perform mechanism operations to fill gaps in the passages they receive (Fig.~\ref{fig_label_07183734}).

\subsection{Mechanism Operations: Results and Discussion}
\label{sec_label_05152802}

For the rack-and-pinion example, we specified ``ラックアンドピニオンの拘束条件'' (Constraints of a Rack-and-Pinion Mechanism) for the abstraction passage and ``ラックアンドピニオンの要約'' (Summary of a Rack-and-Pinion Mechanism) for the phase passage. The model filled the remaining slots as follows.
\begin{experimentoutput}
    \par\noindent\textbf{【Abstraction Passage】}
    \par\noindent\textbf{~~Topic：}ラックアンドピニオン
    \par\noindent\textbf{~~Phase Axis：}拘束条件
    \par\noindent\textbf{~~A1：}回転自由度と直線移動自由度の幾何学的拘束
    \par\noindent\textbf{~~A2：}ピニオンが転がる距離がラックの移動距離に等しいこと
    \par\noindent\textbf{~~A3：}半径$r$、回転角$\theta$、直線変位$x$を用いて$x=r\theta$と表される拘束式
    \smallskip
    \par\noindent\textbf{【Phase Passage】}
    \par\noindent\textbf{~~Topic：}ラックアンドピニオン
    \par\noindent\textbf{~~Abstraction Axis：}要約
    \par\noindent\textbf{~~P1：}歯車伝動
    \par\noindent\textbf{~~P2：}回転運動から直線運動への変換
    \par\noindent\textbf{~~P3：}1と1
    \par\noindent\textbf{~~P4：}$v = r\omega$
\end{experimentoutput}
\noindent (in English)
\begin{experimentoutput}
    \par\noindent\textbf{【Abstraction Passage】}
    \par\noindent\textbf{~~Topic: }Rack and pinion
    \par\noindent\textbf{~~Phase Axis: }Constraints
    \par\noindent\textbf{~~A1: }A geometric constraint between a rotational degree of freedom and a translational degree of freedom
    \par\noindent\textbf{~~A2: }The distance traveled by the rolling pinion is equal to the displacement of the rack
    \par\noindent\textbf{~~A3: }A constraint equation expressed as $x=r\theta$, where $r$ is the radius, $\theta$ is the rotation angle, and $x$ is the linear displacement
    \smallskip
    \par\noindent\textbf{【Phase Passage】}
    \par\noindent\textbf{~~Topic: }Rack and pinion
    \par\noindent\textbf{~~Abstraction Axis: }Summary
    \par\noindent\textbf{~~P1: }Gear transmission
    \par\noindent\textbf{~~P2: }Conversion of rotational motion into linear motion
    \par\noindent\textbf{~~P3: }1 and 1
    \par\noindent\textbf{~~P4: }$v = r\omega$
\end{experimentoutput}

The context frames elicited the intended operations, and the completions were appropriate for both the topic and the requested operations. Within each passage, the descriptions also exhibited some degree of consistency with physical cause-and-effect relationships and engineering principles.

A1 and P4 correspond to the same matrix cell at the intersection of ``要約'' (Summary) and ``拘束条件'' (Constraints). Their contents differed, possibly because ``要約'' (Summary) calls for an abstract description. This discrepancy is understandable given that we performed the operations on rows and columns independently. In future work, we plan to maintain consistency by having both axes share the cell at each intersection. We also need to examine how the order in which operations are performed along the two axes affects the results.

\subsection{Design Intent Injection and Propagation: Results and Discussion}
\label{sec_label_05162827}

To examine how design intent propagates within a passage, we manually edited selected parts of the passages generated in the preceding experiment. We had in mind an omnidirectional drive gear, a rack-and-pinion mechanism with two degrees of freedom. We injected this intent into A1 and P3 as shown below and regenerated the passages.

\begin{itemize}\small
    \item Abstraction Passage: この文章はラックアンドピニオンをベースとした新しい【Topic】機構の拘束条件を説明する。要約すると【\underline{２つの回転自由度と}\allowbreak\underline{２つのxy並進自由度の}\allowbreak\underline{幾何学的拘束}】であり、平たく説明すれば【A2】である。より具体的には【A3】と説明することができる。
    \item Phase Passage: この文章はラックアンドピニオンをベースとした新しい【Topic】機構の要約を説明する。これは【P1】という物理的原理に基づき、【P2】という機械的機能を実現する。入力と出力の個数はそれぞれ【\underline{２と２}】であり、【P4】という拘束関係を満たす。
\end{itemize}
(in English)
\begin{itemize}\small
    \item Abstraction Passage: This passage describes the constraints of a new 【Topic】 mechanism based on a rack and pinion. In summary, it is 【\underline{a geometric constraint}\allowbreak\underline{ between two rotational}\allowbreak\underline{ degrees of freedom and}\allowbreak\underline{ two translational degrees}\allowbreak\underline{ of freedom in the $xy$-plane}】. In simple terms, it is 【A2】. More specifically, it can be described as 【A3】.
    \item Phase Passage: This passage provides a summary of a new 【Topic】 mechanism based on a rack and pinion. It is based on the physical principle of 【P1】 and performs the mechanical function of 【P2】. The numbers of inputs and outputs are 【\underline{2 and 2}】, respectively, and the mechanism satisfies the constraint relation 【P4】.
\end{itemize}

\noindent The regenerated passages contained the following entries.
\begin{experimentoutput}
    \par\noindent\textbf{【Abstraction Passage】}
    \par\noindent\textbf{~~Topic：}2次元
    \par\noindent\textbf{~~A1：}（意図注入セル）２つの回転自由度と２つのxy並進自由度の幾何学的拘束
    \par\noindent\textbf{~~A2：}各軸について、ピニオンが転がる距離がラックの移動距離に等しいこと
    \par\noindent\textbf{~~A3：}半径$r$、回転角$\theta$、直線変位$x$を用いて、各軸で$x=r\theta$が成り立つ拘束式
    \smallskip
    \par\noindent\textbf{【Phase Passage】}
    \par\noindent\textbf{~~Topic：}2自由度直動
    \par\noindent\textbf{~~P1：}歯車伝動
    \par\noindent\textbf{~~P2：}回転運動から直線運動への変換
    \par\noindent\textbf{~~P3：}（意図注入セル）2と2
    \par\noindent\textbf{~~P4：}$v_1 = r\omega_1, v_2 = r\omega_2$
\end{experimentoutput}
\noindent (in English)
\begin{experimentoutput}
    \par\noindent\textbf{【Abstraction Passage】}
    \par\noindent\textbf{~~Topic: }Two-dimensional
    \par\noindent\textbf{~~A1: }(Intent-injected cell) A geometric constraint between two rotational degrees of freedom and two translational degrees of freedom in the $xy$-plane
    \par\noindent\textbf{~~A2: }For each axis, the distance traveled by the rolling pinion is equal to the displacement of the rack
    \par\noindent\textbf{~~A3: }A constraint equation in which $x=r\theta$ holds for each axis, where $r$ is the radius, $\theta$ is the rotation angle, and $x$ is the linear displacement
    \smallskip
    \par\noindent\textbf{【Phase Passage】}
    \par\noindent\textbf{~~Topic: }Two-degree-of-freedom linear motion
    \par\noindent\textbf{~~P1: }Gear transmission
    \par\noindent\textbf{~~P2: }Conversion of rotational motion into linear motion
    \par\noindent\textbf{~~P3: }(Intent-injected cell) 2 and 2
    \par\noindent\textbf{~~P4: }$v_1 = r\omega_1, v_2 = r\omega_2$
\end{experimentoutput}

In both passages, the regenerated entries reflected the design intent injected into a single slot. The changes propagated within each passage in a way that preserved internal consistency. These results suggest that users can guide text generation by injecting design intent and allowing it to propagate.

\section{Conclusion}
\label{sec_label_04012621}

We investigated the feasibility of using structured natural language to guide mechanism operations in a learned representation space. In the rack-and-pinion example, context frames elicited plausible results for the intended operations. We also found that injecting design intent into part of a passage could guide generation as the intent propagated through that passage. Future work will address how to maintain consistency at the intersections of rows and columns and how the order of operations along the two axes affects the results. The feasibility of using representations other than natural language also warrants investigation.

\ifCLASSOPTIONcaptionsoff
\newpage
\fi

\bibliographystyle{IEEEtran}
\bibliography{bibfiles}

\end{document}